\documentclass[manuscript,screen,nonacm]{acmart}
\AtBeginDocument{%
  }

\usepackage{makecell}

\setcopyright{none}
\renewcommand\footnotetextcopyrightpermission[1]{}

\begin{document}

\title{Eliciting Applicants' Perceptions of Fairness in Algorithmic Hiring}

\author{Jieyi Zhang}
\affiliation{%
  \institution{Nanyang Technological University}
  \city{Singapore}
  \country{Singapore}}
\email{jieyi002@e.ntu.edu.sg}

\author{Ye Duan}
\affiliation{%
  \institution{The Chinese University of Hong Kong}
  \city{Hong Kong SAR}
  \country{China}}
\email{1155214335@link.cuhk.edu.hk}

\author{Liyang Zhang}
\affiliation{%
  \institution{Shenzhen University}
  \city{Shenzhen}
  \country{China}}
\email{l1.young.zzz1@gmail.com}

\author{Ng Chiu Hung}
\affiliation{%
  \institution{The Chinese University of Hong Kong}
  \city{Hong Kong SAR}
  \country{China}}
\email{1155212365@link.cuhk.edu.hk}

\author{Kaihang Zhang}
\correspondingauthor
\affiliation{%
  \institution{Harbin Institute of technology}
  \city{Harbin}
  \country{China}}
\email{24b310006@stu.hit.edu.cn}

\renewcommand{\shortauthors}{Zhang et al.}

\begin{abstract}

With the increasing adoption of algorithmic hiring systems, concerns about their fairness have grown. Efforts to enhance fairness largely take the decision-maker’s perspective, designing and assessing algorithms at the system level against particular fairness metrics (e.g., statistical parity (SP) and equalized odds (EO)). Applicants, however, may perceive fairness differently. As decision subjects, they typically see only their own outcome and, at best, a few other applicants’ outcomes. Their judgment of whether the decision they received was fair is therefore constructed by comparing it with those of other applicants. Drawing on social comparison theory and equity theory, we conceptualize perceived fairness as a judgment constructed through this comparison process, and develop a tool for tracing how it forms and evolves in the algorithmic hiring process.
In this tool, a simulated algorithm screens applicants’ resumes and selects candidates for the next stage. Participants are instructed to play the role of job applicants and select a resume with structured attributes, after which they are informed of their hiring decisions. Other applicants’ resumes and decisions are then disclosed progressively. After each round of disclosure, participants rate how fair they perceive their decision to be. A final questionnaire elicits the referents they compared themselves with and the underlying rationale. A pilot study demonstrates the feasibility of the tool. We further discuss how researchers can configure what is disclosed and how, creating different comparison conditions to study how perceived fairness forms, changes, and diverges from the fairness pursuit at the system level.

\end{abstract}

\keywords{perceived fairness; fairness elicitation; algorithmic hiring}

\maketitle

\section{Introduction}

Algorithmic hiring systems are increasingly employed to support human recruiters in decision-making across the recruitment pipeline~\cite{fabris2025fairness, kochling2020discriminated, raghavan2020mitigating, lambrecht2019algorithmic, koren2024gatekeeper}, which typically comprises four stages: sourcing, screening, interviewing, and selection~\cite{bogen2018help,fabris2025fairness}. At the screening stage, for instance, such systems often take the form of machine classifiers that evaluate candidates against relatively structured criteria and either accept or reject them~\cite{fabris2025fairness,raghavan2020mitigating, koren2024gatekeeper}. Although these systems are expected to make more accurate and consistent decisions, they may perpetuate, or even amplify, human bias encoded in historical data~\cite{dolata2022sociotechnical,raghavan2020mitigating,li2021algorithmic,tarafdar2026catch}.

In response, researchers and practitioners have made substantial efforts to detect and mitigate discrimination in hiring outcomes~\cite{raghavan2020mitigating,singh2024algorithms,fabris2025fairness,chhabra2025unmasking}. A common practice is to anchor on particular fairness metrics, such as statistical parity (SP) and equalized odds (EO)~\cite{hardt2016equality,dwork2012fairness}, and to design systems so that decisions across the applicant population meet the chosen criterion at the system level. These efforts, however, take the perspective of decision-makers, who define the criteria, observe all outcomes, and are authorized to modify them. As decision subjects, applicants typically cannot see decisions beyond their local sphere: they see only their own outcome and, at best, a few others' outcomes. Their perceived fairness may therefore differ from fairness at the system level. These perceptions matter: even when systems are fairness-aware, applicants may still feel unfairly treated~\cite{wang2020factors, juijn2023perceived}, and such feelings may drive them to subsequent negative behaviors, such as lowering their effort levels~\cite{shimao2025strategic} or even withdrawing from the hiring process~\cite{koren2024gatekeeper}.

This necessitates a better understanding of how applicants’ perceived fairness forms. Under limited information, applicants likely evaluate themselves by comparing with others~\cite{festinger1954social} and, further, form fairness perceptions based on this comparison~\cite{adams1965inequity}. Whom they compare with, i.e., the referents they choose, depends on the relevance of others and the information available about them~\cite{kulik1992referent}. Applicants may compare themselves with candidates they believe to be comparable, a judgment that rests on the attributes each applicant considers salient. Moreover, the choice of referents may shift as information accumulates~\cite{kulik1992referent}; in screening, the profiles and results of other candidates are revealed progressively, so applicants’ perceptions may change accordingly. Perceived fairness should thus be understood not only as a judgment of the final outcome, but as one that builds up as applicants receive more information.

We develop a tool for eliciting applicants' perceived fairness in algorithmic hiring. The tool revolves around three design goals.
First, we trace how perceived fairness forms and evolves as participants learn their own outcome and are then progressively exposed to other applicants' outcomes (\textbf{G1}).
Second, we relate this trajectory to system-level fairness, measuring how it deviates from fairness metrics (\textbf{G2}).
Third, we uncover the referents they compare themselves with and the underlying rationale (\textbf{G3}).

In this tool, we construct a simulated algorithmic hiring system that screens the resumes of a pool of job applicants and selects qualifiers for the next stage. Participants are instructed to play the role of job applicants and select a resume composed of structured attributes commonly used in hiring decisions, such as gender, race, educational background, work experience, and skills. They are then informed of their decision (i.e., accept or reject), after which other applicants' resumes and decisions are disclosed batch by batch. After each batch, participants rate how fair they perceive their decision to be. A final questionnaire asks the referents they compared themselves with and the rationale underlying their ratings. 

A pilot study demonstrates the feasibility of the tool with respect to its design goals. As the disclosed outcomes gradually approached SP at the system level, participants' perceived fairness rose as they learned more about other applicants' outcomes, especially among those who were rejected. However, perceived fairness did not follow the fairness metric in lockstep: most of its increase occurred early, while the SP gap was still large, and it leveled off as the gap closed. Participants reported anchoring their judgments on job-relevant attributes (e.g., work experience and technical skills), the overall pattern of outcomes, and, for some, specific similar applicants.

The tool is also configurable: by modifying what is disclosed and how, researchers can explore the conditions under which perceived fairness forms and changes. For example, by varying the fairness-metric constraint when sampling the candidate pool from the original dataset, researchers can study how perceived fairness responds to the metric adopted at the system level.

We make the following contributions:
\begin{itemize}
    \item Conceptualize perceived fairness in algorithmic hiring as a judgment constructed through comparison.
    \item Present a tool that includes four core modules and their configurable options for eliciting perceived fairness.
    \item Demonstrate the feasibility of the tool in a pilot study with 57 participants.
\end{itemize}

The rest of the paper is organized as follows. Section~\ref{sec:related} reviews related work. Section~\ref{sec:framework} presents the framework and its base setting. Section~\ref{sec:pilot} reports the results of a pilot study. Section~\ref{sec:OptionalDesign} discusses how researchers can configure the framework. Section~\ref{sec:discussion} discusses implications and limitations.

\section{Related Work} 
\label{sec:related}
\subsection{Perceived Fairness of Algorithmic Hiring}

Applicants are in a relatively vulnerable position in hiring: they depend on the outcome for employment, and they have little access to how decisions are made~\cite{yam2021human,yuan2025multi}. Algorithmic hiring can deepen this asymmetry, as decisions are often produced by opaque “black-box” systems that are difficult to inspect or contest for applicants~\cite{burrell2016machine,afnan2021asymmetries,muller2025practical}. How applicants experience such processes therefore deserves attention. One particular concern is whether they perceive the process and its outcomes as fair~\cite{yuan2025multi,muller2025practical}. Accordingly, a growing body of work examines applicants' fairness perceptions of algorithmic hiring~\cite{lavanchy2023applicants,acikgoz2020justice,starke2022fairness,ochmann2024perceived}.

One stream of these studies compares applicants' fairness perceptions of human and algorithmic decision-makers, and finds that algorithmic decision-makers are generally perceived as less fair~\cite{acikgoz2020justice,lavanchy2023applicants,newman2020eliminating}. For example, AI-based interviewing is perceived as less fair than human-based interviewing~\cite{acikgoz2020justice}, and fully algorithm-driven hiring as less fair than human-only or algorithm-assisted hiring~\cite{lavanchy2023applicants}. Even identical decisions are judged less fair when made by algorithms~\cite{newman2020eliminating}. This is attributed to the belief that algorithms fail to recognize applicants' uniqueness~\cite{lavanchy2023applicants} and rely on less accurate information~\cite{newman2020eliminating}.
For algorithmic hiring, studies further investigate the factors that influence fairness perceptions. One common factor lies in the system design. For example, \citet{ochmann2024perceived} show that transparency and anthropomorphism of a hiring system enhance applicants' fairness perceptions. Similarly, \citet{shulnertal2023enhancing} suggest that explanations of algorithmic decisions affect fairness perceptions, and that their effect depends on how well they fit the audience. In addition to design, perceived fairness also varies with the decision context and the applicants themselves. For instance, algorithmic decisions are more likely to be perceived as fair when individuals receive favorable outcomes~\cite{wang2020factors}. Females generally report lower perceptions of fairness than males~\cite{zhang2022examining,malin2025rejected}.

Despite the rich research on the factors that influence perceived fairness, less is known about how it forms. This may be because many of these studies adopt a cross-sectional design, measuring perceived fairness at a single point of time, whereas its formation builds up gradually and changes over time. In practice, applicants likely form fairness perceptions by comparing themselves with others~\cite{festinger1954social,adams1965inequity} under incomplete information, so each newly observed outcome of others may shape how fair they perceive the algorithmic decision to be. To better capture this formation, we propose a tool that repeatedly elicits applicants' perceived fairness in algorithmic hiring as more information is disclosed.

\subsection{Eliciting Fairness Perception}

Existing studies have used different approaches to examine how people perceive the fairness of algorithmic systems. The most common are experimental designs that present participants with sets of scenarios, models or outcomes and ask them to rate the fairness of each or to choose between them~\cite{srivastava2019mathematical,saxena2019fairness,harrison2020empirical,haider2024crowdsourced,alkhathlan2024balancing,juijn2023perceived}. In these designs, the conditions presented to participants are mainly constructed to differ in the formal fairness metrics they satisfy. For example, \citet{harrison2020empirical} ask participants to rate the fairness of bail-decision models that trade-off equalized accuracy against equalized false positive rate across racial groups; \citet{alkhathlan2024balancing} invite participants to rate scholarship rankings that differ in ranking fairness metrics, namely normalized discounted Kullback-Leibler divergence (NDKL) and average rank parity (ARP); and \citet{juijn2023perceived} direct participants to rate recruitment algorithms that adhere to either demographic parity or equality of opportunity. FairCeptron~\cite{ahnert2021fairceptron} packages this design into a framework that generates scenarios, collects a fairness rating for each, and analyzes the ratings against fairness metrics. Such designs thus not only measure fairness perceptions but also reveal which metric(s) align more closely with them.

Other approaches go beyond ratings to elicit the reasoning and preferences behind fairness perceptions, often through interactive interfaces and toolkits~\cite{srivastava2019mathematical, cheng2021soliciting, nakao2022toward, luo2025earn, shen2021value, shen2022model}. For example, \citet{srivastava2019mathematical} ask participants to explain their choices, either in free text or by selecting a demographic group and a benefit metric from drop-down menus. \citet{cheng2021soliciting} let participants explore an interface and think aloud while comparing algorithmic decisions in child maltreatment screening, and \citet{nakao2022toward} adjust the feature weights of a loan decision model, allowing expressions of what a fair decision should look like. \citet{luo2025earn} explain fairness metrics to non-experts, elicit their metric preferences and support them in negotiating a consensus. Toolkits such as Value Cards~\cite{shen2021value} and the Model Card Authoring Toolkit~\cite{shen2022model} support deliberation among stakeholders about the values embedded in a model.

These approaches mostly elicit what people consider fair, with participants evaluating scenarios, models or outcomes as third parties. Less supported is eliciting the perceived fairness of a decision that affects the participants themselves, which may be shaped by how that decision compares with others', and tracing how it forms as the they learns about others' outcomes. Building upon these designs, we propose a tool to fill this gap. It elicits job applicants' perceived fairness of their own outcome in algorithmic hiring repeatedly as their peers' outcomes are disclosed, and elicits the rationale behind their judgments through a final questionnaire. By relating the resulting trajectories of perceived fairness to formal fairness metrics, the tool further reveals when perceived fairness aligns with, or deviates from, the system-level fairness that these metrics define.

\section{Tool Design}
\label{sec:framework}

\subsection{Overview}
\label{sec:overview}
\begin{figure}[t]
  \centering
  \includegraphics[width=\linewidth]{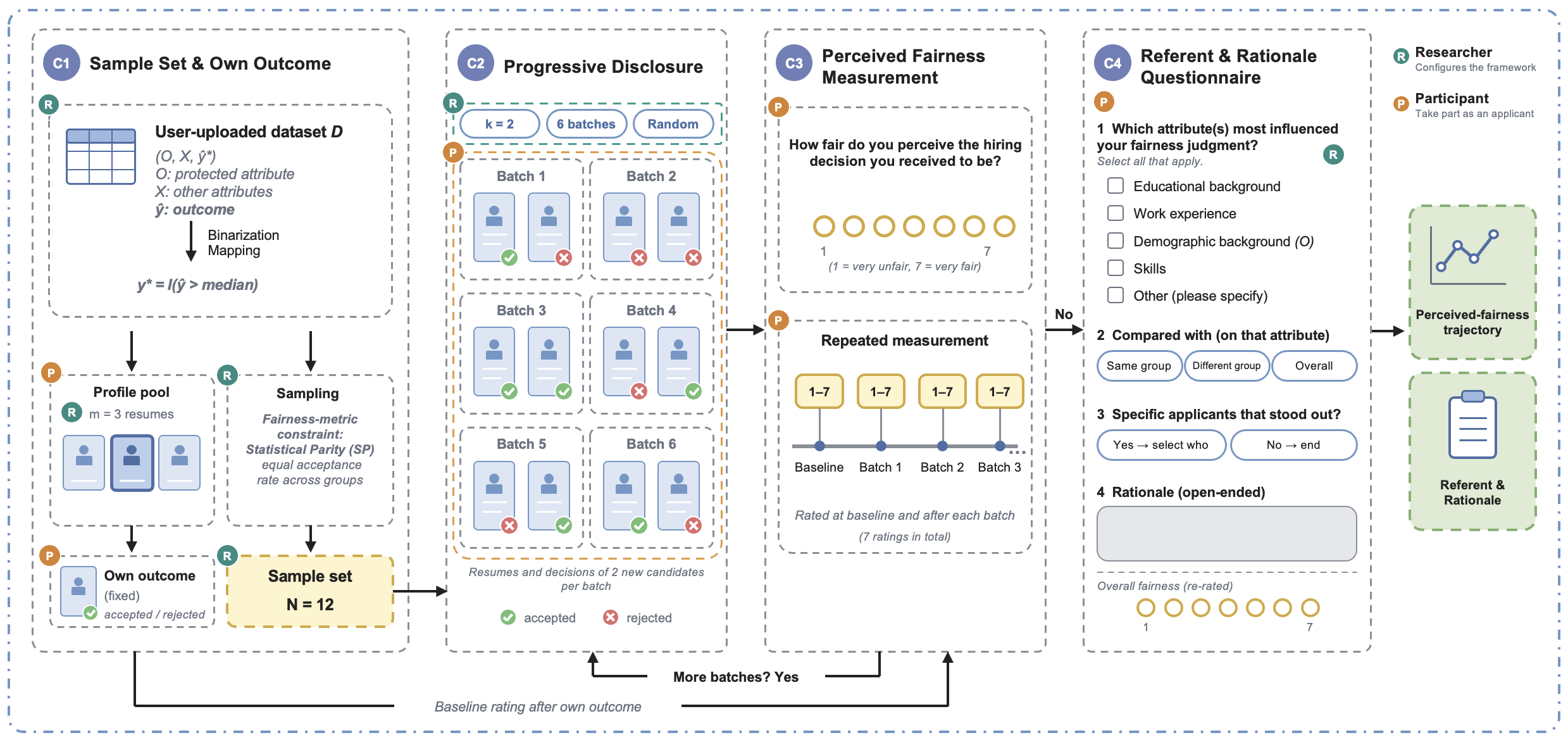}
  \caption{Overview of the framework.}
  \label{fig:framework}
\end{figure}

Figure~\ref{fig:framework} gives an overview of the tool, which elicits participants' perceived fairness of the decision made by an algorithmic hiring system, i.e., a system that makes hiring decisions based solely on structured features of candidates. 
In C1, the participant chooses one of several profiles as their own and receives its hiring outcome, while a candidate pool is sampled from the uploaded dataset. The participant is also informed that the hiring system has no fixed hiring quota: each candidate is decided independently, so one candidate's outcome does not affect another's.
In C2, the profiles and outcomes of these candidates are disclosed to the participant in progressive batches.
In C3, the participant repeatedly rates the perceived fairness of the hiring decision they received, first as a baseline after learning their own outcome and then after each batch.
Once all batches have been disclosed, C4 collects the referent and rationale behind these ratings through a questionnaire.
Together, the tool allows us to trace how perceived fairness forms and evolves as information about other applicants is progressively disclosed. In this section, we describe the process of the tool under its default options.

\subsection{Sample Set \& Own Outcome}
\label{sec:data-instantiation}
First, a dataset will be uploaded to investigate participants' perceived fairness of the outcomes generated by an existing hiring system. This dataset is formalized as a triple $\mathcal{D} = (O, X, y^*)$, where $O$ denotes the protected attributes, $X$ the remaining attributes, and $y^*$ the outcome variable evaluated for fairness. Here, $y^*$ is the binary form of the outcome in the dataset, which can be either a ground-truth label $y$ or a system decision $\hat{y}$.
This binary form is required because participants see each outcome as a hiring decision (e.g., offer extended vs.\ rejected) and the fairness metrics $\phi$ are defined over binary outcomes. If the outcome in the uploaded dataset is not binary, the tool therefore applies a binarization mapping as a preprocessing step. Rules depend on the type of the original labels:
\begin{itemize}
    \item \textbf{Numerical labels}: If the original label $y_i$ or model prediction score $\hat{y}_i$ is continuous, it is binarized at its sample median, $\theta^{\text{med}}_{y}$ or $\theta^{\text{med}}_{\hat{y}}$, such that $y^*_i = \mathbb{I}(y_i > \theta^{\text{med}}_{y})$ and $\hat{y}^*_i = \mathbb{I}(\hat{y}_i > \theta^{\text{med}}_{\hat{y}})$. This yields approximately balanced positive and negative outcomes.
    \item \textbf{Multi-class labels}: If the original labels contain multiple discrete categories (e.g., multi-tier ratings such as reject, interview, hire), a one-vs-rest mapping is applied by default, in which the target positive category is assigned to $y^* = 1$ and all remaining categories to $y^* = 0$.
\end{itemize}

Based on $\mathcal{D}$, $m=3$ profiles are drawn as a profile pool. The participant chooses one of them as their own and receives its outcome, and the other two profiles are returned to the dataset. From the dataset, $N=12$ profiles are drawn as a sample set under a SP constraint.

\subsection{Progressive Disclosure}
After the participant receives their own outcome, profiles and outcomes of the other applicants in the sample set will be disclosed progressively. The sample set is constructed under the SP constraint, so applicants from different groups of the protected attribute $O$ receive positive outcomes at similar rates. By default, each batch is then randomly drawn from these groups without replacement until all $N=12$ profiles have been disclosed. With a batch size of $k=2$, this results in 6 batches. Because batches are drawn at random, the composition of each batch, and thus how fair the disclosed outcomes appear so far, can vary across batches and participants.

A small batch size and multiple batches are chosen to keep the amount of new information per step manageable for participants, while still yielding repeated observations of how their perceptions change as information accumulates. With $k=2$ and 6 batches, the framework collects seven ratings per participant: one baseline rating and one after each batch (see Section~\ref{sec:measurement}).

\subsection{Perceived Fairness Measurement}
\label{sec:measurement}
The participant's perceived fairness is recorded repeatedly. After learning their own outcome, the participant answers the question ``How fair do you perceive the hiring decision you received to be?'' on a 1--7 scale (1 = very unfair, 7 = very fair), which gives a baseline rating. The same question will be answered again after each batch disclosed in C2, including the last one, which yields seven ratings in total. These ratings form a perceived-fairness trajectory that can be compared with formal fairness metrics computed over the information disclosed so far.

\subsection{Referent \& Rationale Questionnaire.}
After the final rating in C3, participants proceed to Module C4. They first select the applicant attributes that most strongly shaped their fairness judgments, from the fixed options educational background, work experience, demographic background, skills, and other (please specify). Next, for each selected attribute, they report whom they compared themselves with: applicants in the same group as themselves, applicants in a different group, or all applicants overall. Participants then indicate whether any specific applicant stood out in shaping their judgments and, if so, select which applicant(s). Finally, they answer an open-ended question explaining their rationale and rate the fairness of their own hiring outcome once more. This module supplements the explanatory information not captured by trajectory ratings, enabling participants to articulate the considerations they draw from qualifications, demographic features, and specific comparison targets.

\section{Pilot Study}
\label{sec:pilot}
To evaluate our proposed tool, we conducted a pilot study using synthetic hiring data, which we uploaded to the tool as the dataset $\mathcal{D}$. The dataset simulates applications for a front-end developer role at a Dutch company and comprises 20 applicants. Each applicant is characterized by gender, nationality, educational background, work experience, the number of technical requirements satisfied, and supplementary technical skills. \textit{Gender} serves as the protected attribute $O$ for sample set construction and fairness auditing. In the pilot study, the tool draws $m=3$ profiles as the profile pool, constructs a sample set of $N=12$ other applicants under the SP constraint, and discloses them in six batches of $k=2$ applicants each.

\subsection{Perceived Fairness Trajectory}
We tracked participants' perceived fairness at baseline and after each of the six disclosure batches. Their perceived fairness evolved gradually as information about other candidates was revealed (Friedman test, \(p=0.010\)). The rating after the final batch (\(M=5.11\)) was significantly higher than the baseline rating (\(M=4.47\); Wilcoxon signed-rank test, \(p=0.020\)).

\begin{figure}[h]
  \centering
  \includegraphics[width=\linewidth]{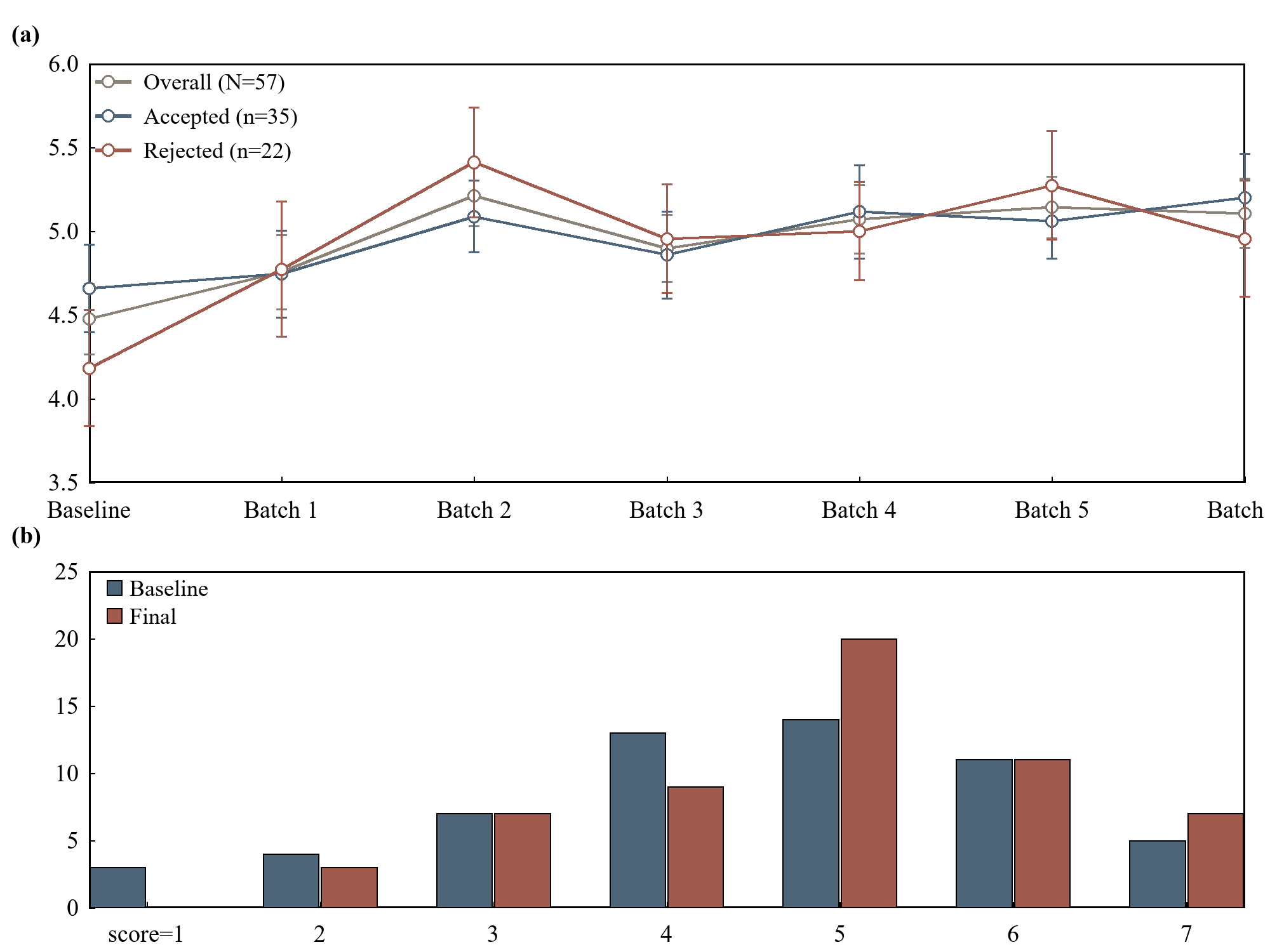}
  \caption{(a)Mean perceived fairness (1–7 scale) at baseline and after each of the six progressive disclosure batches. (b)Distribution of perceived-fairness ratings at baseline and after the closing questionnaire.}
  \label{fig_trajectory_distribution}
\end{figure}

Stratifying by own outcome, the increase was concentrated among rejected participants. They reported a lower baseline rating (\(M=4.18\)) and showed a larger increase, reaching \(M=4.95\) after the final batch (Wilcoxon signed-rank test, \(p=0.037\)). Accepted participants began much higher than the midpoint of the rating scale (\(M=4.66\)), and their subsequent change was non-significant (final \(M=5.20\); \(p=0.172\)). No significant between-group difference emerged in any individual round (Mann–Whitney \(p \ge 0.187\)). This suggests that, in our sample, own outcome was associated less with a stable gap between groups than with how ratings changed as information was disclosed, with the change most visible among participants who received a negative outcome. Overall, the distribution of ratings shifts rightward from baseline to the final measurement (Figure~\ref{fig_trajectory_distribution}).

\subsection{Perceived Fairness and System-Level Fairness}
\label{sec:pf-sp}
To relate perceived fairness to system-level fairness, we computed the cumulative SP gap over all applicants disclosed up to each batch (Table~\ref{tab:pf-metric}). The gap decreased from $M=0.49$ after Batch~1 to $M=0.00$ after Batch~6, while the perceived fairness increased from $M=4.47$ at baseline to $M=5.11$. However, they did not move in lockstep. Most of the perceived fairness increase occurred by Batch~2 ($M=5.21$), when the SP gap was still large ($M=0.44$); as the gap then narrowed to zero, perceived fairness changed little ($M=4.89$--$5.21$). Even when the disclosed set was exactly statistically fair, mean perceived fairness remained around 5 on the 7-point scale ($SD=1.55$). Because the cumulative gap shrinks by construction as more applicants are disclosed, it is confounded with the amount of information in our single-condition pilot study, so we interpret these patterns as descriptive.

\begin{table}[h]
\centering
\small
\caption{Perceived fairness (PF) and cumulative statistical-parity gap (SP)
across disclosure rounds.}
\label{tab:pf-metric}
\begin{tabular}{l c c c}
\hline
\textbf{Batch} & \textbf{PF $M$ (SD)} & \textbf{SP $M$ (SD)} \\ \hline
Baseline & 4.47 (1.57) & -- \\
Batch 1  & 4.75 (1.66) & 0.49 (0.51) \\
Batch 2  & 5.21 (1.36) & 0.44 (0.28) \\
Batch 3  & 4.89 (1.51) & 0.28 (0.25) \\
Batch 4  & 5.07 (1.52) & 0.19 (0.15) \\
Batch 5  & 5.14 (1.37) & 0.07 (0.10) \\
Batch 6  & 5.11 (1.55) & 0.00 (0.00) \\ \hline
\end{tabular}
\end{table}

\subsection{Referents and Rationales}
Participants reported which applicant attributes exerted the strongest influence on their fairness judgments. Job-relevant attributes dominated responses: work experience (77.2\%) and technical skills (70.2\%) were selected most frequently, followed by educational background (47.4\%). By contrast, only 21.1\% of participants selected demographic attributes, including the protected attribute \textit{gender}. Within a candidate pool constrained for gender parity, participants therefore anchored their fairness judgments on job-relevant features.

\begin{figure}[t]
  \centering
  \includegraphics[width=\linewidth]{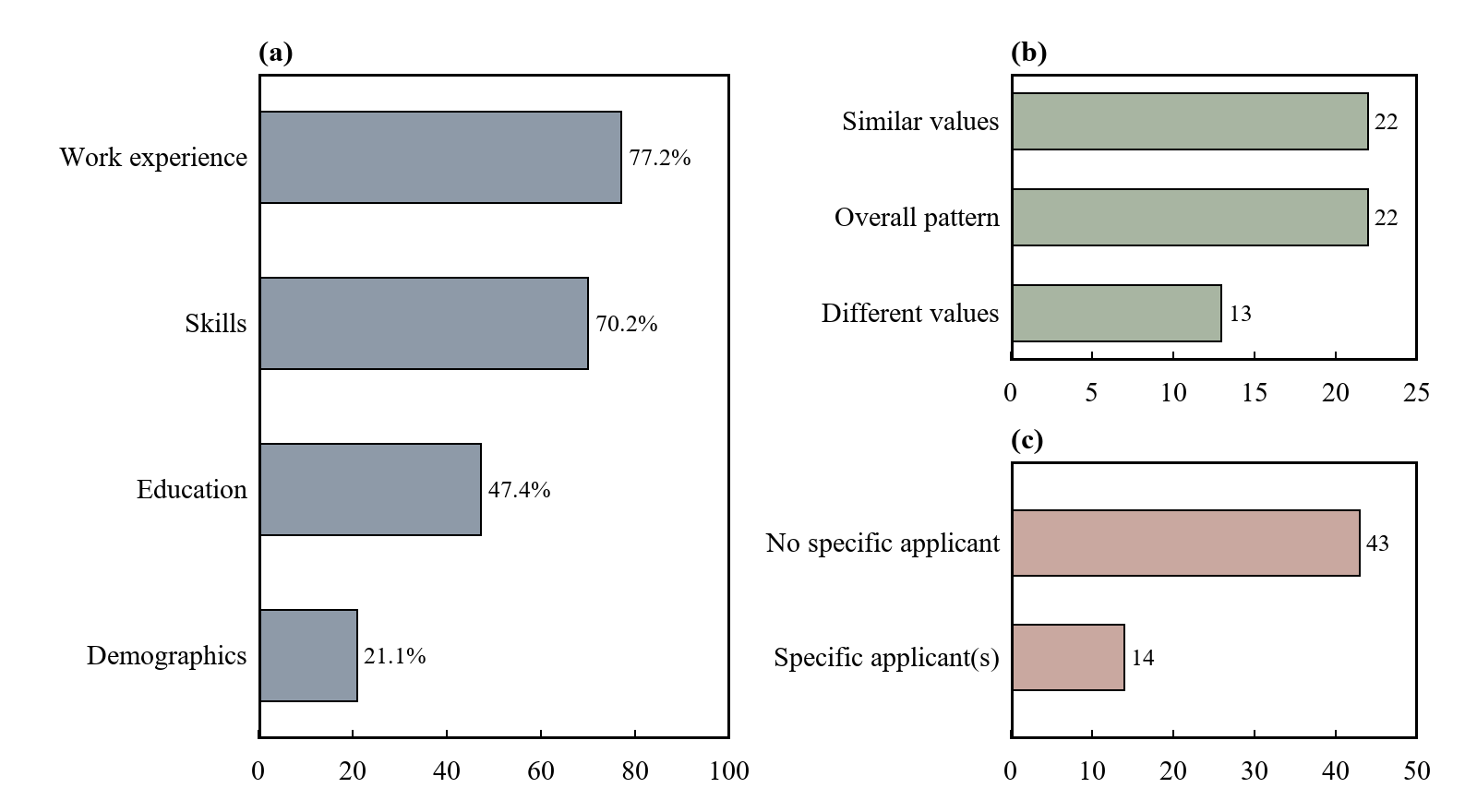}
  \caption{Attributes and referents underlying participants' fairness judgments. (a) Percentage of participants selecting each applicant attribute as most influential (multi-select). (b) Number of participants primarily comparing themselves with applicants holding similar attribute values, with all applicants, or with applicants holding different values. (c) Number of participants reporting that a specific applicant stood out versus judging mainly from the overall pattern.}
  \label{fig:attributes_referents}
\end{figure}

Regarding compariosn referents, participants were split between comparing themselves to applicants with similar attribute values (38.6\%) and comparing themselves to the full applicant pool (38.6\%), while relatively few selected comparison against applicants with different attribute values (22.8\%). Aligned with the overall-pattern assessment, 75.4\% of participants reported that no single applicant stood out prominently, and their judgments relied primarily on aggregate patterns; 24.6\% indicated that one or more specific applicants exerted a notable influence on their evaluations.

Participants’ open-ended explanations centered on comparisons with similar others. For instance, they noted that “\textit{applicants with work experience comparable to mine were also rejected,}” or, conversely, “\textit{applicants with weaker qualifications than mine were accepted.}” A recurrent theme was the perceived mismatch between applicants’ qualifications and their hiring outcomes, with participants focusing primarily on qualification-related information. A small subset of responses also referenced factors outside the structured attribute records, such as interview performance.

\subsection{Robustness Test}
We assessed the robustness of our core conclusion that perceived fairness rises monotonically with successive disclosure.

The Page trend test — a nonparametric test tailored for evaluating monotonically ordered trends (as opposed to pairwise differences across rounds) — confirmed a monotonic upward trend in perceived fairness over the disclosure sequence (\(L=6624.5\), \(z=2.79\), \(p=0.005\)).

The sign test, which is robust to outliers and does not rely on distributional assumptions, indicated that more participants exhibited rating increases than decreases from baseline to the final batch. Among the 42 non-tied observations, 31 participants showed an increase and 11 showed a decrease (\(p=0.003\)).

The observed effect is robust to alternative analytic sample definitions. When including seven participants who completed all fairness ratings but exited before finishing the final questionnaire (\(N=64\)), the baseline-to-final increase remained statistically significant (\(M=4.39 \to M=5.12\); Wilcoxon signed-rank test, \(p=0.006\)). This pattern was again concentrated among rejected participants (\(p=0.022\)), while the effect for accepted participants was non-significant (\(p=0.103\)).

Collectively, these supplementary tests replicate the finding that perceived fairness increases as peer information accumulates, supporting the validity and robustness of our core results.

\subsection{Summary}
In sum, this pilot study suggests that the tool can trace how perceived fairness forms and evolves as information about other applicants is disclosed. Over progressive disclosure, the cumulative SP gap of the disclosed outcomes gradually decreased to zero, as the sample set was constructed under the SP constraint. Over the same period, participants' perceived fairness increased significantly, and this increase was concentrated among participants who received a rejected outcome. However, perceived fairness did not track the fairness metric in lockstep: it rose early, when the SP gap had only just begun to decrease, and changed little as the gap narrowed to zero. Participants anchored their judgments primarily on job-relevant attributes and on the overall pattern of outcomes, while some relied on comparisons with specific, similar applicants. These findings demonstrate the feasibility of our tool with respect to its three design goals. They also provide preliminary support for treating perceived fairness as a dynamic, referent-dependent judgment that can be traced across disclosure steps and examined in relation to system-level fairness.

\section{Optional Design of the Tool}
\label{sec:OptionalDesign}
The tool supports flexible parameter tuning, which allows researchers to investigate more complex or customized algorithmic hiring systems.

\subsection{Sample Set \& Own Outcome.}
In C1a (data source), the tool by default uses the dataset uploaded by the researcher. Alternatively, a synthetic dataset with the same structure can be generated by specifying the number (C1a-1) and the distribution (C1a-2) of attributes. The participant selects one profile from $m$ candidate profiles (C1b), where $m$ can be set by the researcher, and receives its hiring outcome from the dataset. This outcome stays fixed throughout the study and serves as the participant's own outcome. Next, the tool forms a sample set of $N$ candidates (C1c) from the dataset, using one of two sampling modes (C1d). \emph{Random} sampling draws the $N$ candidates uniformly from the dataset. \emph{Fairness-constrained} sampling draws the $N$ candidates so that the sample set satisfies a fairness metric chosen by the researcher (C1d-1), such as SP, EO, or EOpp.

\begin{table}[t]
\centering
\small
\caption{Details of the options}
\label{tab:detailsOptions}
\begin{tabular}{l p{3.6cm} p{8.5cm}}
\toprule
 & Option & Description \\
\midrule
\multicolumn{3}{l}{\textbf{Sample Set \& Own Outcome (C1)}} \\
\midrule
(C1a) & Data source & Two alternatives:\newline
\hspace*{1em}\textit{User-uploaded dataset}: the dataset provided by the researcher.\newline
\hspace*{1em}\textit{Synthetic dataset}: a generated dataset with the same structure as the uploaded one. \\
(C1a-1) & Attribute count & Number of attributes in the \textit{synthetic dataset}. \\
(C1a-2) & Attribute distribution & Distribution of the attributes in the \textit{synthetic dataset}. \\
(C1b) & Number of candidate profiles & Number of profiles from which the participant selects one. \\
(C1c) & Sample size & Number of candidates in the sample set that the tool draws. \\
(C1d) & Sampling mode & Two alternatives:\newline
\hspace*{1em}\textit{Random}: draws candidates uniformly at random.\newline
\hspace*{1em}\textit{Fairness-constrained}: draws candidates so that the sample set satisfies a chosen fairness metric. \\
(C1d-1) & Fairness metric for sampling & Fairness metric enforced in the \textit{fairness-constrained sampling mode}. \\
\midrule
\multicolumn{3}{l}{\textbf{Progressive Disclosure of Others' Outcomes (C2)}} \\
\midrule
(C2a) & Batch size & Number of candidates disclosed in each batch. \\
(C2b) & Number of batches & Total number of sequential disclosure batches. \\
(C2c) & Batch composition rule & Two alternatives:\newline
\hspace*{1em}\textit{Random}: each batch is drawn uniformly from the undisclosed candidates.\newline
\hspace*{1em}\textit{Trajectory-specified}: each batch is drawn so that the fairness metric of the disclosed candidates matches a target value $v_t$ after batch $t$. \\
(C2c-1) & Fairness metric for trajectory & Fairness metric defining the trajectory in the \textit{trajectory-specified mode}. \\
(C2c-2) & Evaluation scope & Scope of the metric in the \textit{trajectory-specified} mode:\newline
\hspace*{1em}\textit{Per batch}: current batch only.\newline
\hspace*{1em}\textit{Cumulative}: all candidates disclosed so far. \\
\midrule
\multicolumn{3}{l}{\textbf{Referent \& Rationale Questionnaire (C4)}} \\
\midrule
(C4a) & List of attributes & List of attributes offered as options in the questionnaire. \\
(C4b) & Number of sampled attributes & Number of attributes sampled from the dataset and offered as options. \\
\bottomrule
\end{tabular}
\end{table}

\subsection{Progressive Disclosure of Others' Outcomes.}
In this module, the batch size $k$ (C2a) and the number of batches $N/k$ (C2b) are configurable. The tool also controls how each batch is composed (C2c). In \emph{random} disclosure, each batch is drawn at random from the candidates not yet disclosed. In \emph{trajectory-specified} disclosure, the researcher specifies a target value of a fairness metric after each batch ($v_1, v_2, \dots$), and each batch is drawn so that the disclosed outcomes match its target. The sequence of targets defines the trajectory that participants experience. For example, a gradually decreasing sequence of an unfairness metric such as the SP gap simulates outcomes that become progressively fairer, whereas a constant sequence keeps the level of fairness fixed throughout the disclosure.

This mode supports two further options. The first is the fairness metric that defines the trajectory (C2c-1), which can be the same as or different from the metric used in C1d-1. The second is the evaluation scope over which the metric is computed (C2c-2): the current batch only (\emph{per batch}) or all candidates disclosed so far (\emph{cumulative}). Trajectory-specified disclosure does not require fairness-constrained sampling in C1, so the metric over the disclosed candidates can follow a trajectory that differs from that of the full sample set. 

\subsection{Questionnaire}
In C4, researchers can configure the list of attributes from which participants select those that most influenced their fairness judgments. The list can be defined by the researcher (C4a), and it always includes the protected attributes $O$. Alternatively, a given number of attributes (C4b) can be sampled from the remaining attributes $X$ in the dataset and added to $O$ to form the list.

\section{Implications and Limitations}
\label{sec:discussion}
\subsection{Implications}
As participants received information about other applicants' outcomes, their perceived fairness increased, particularly among those who had been rejected. Although the trajectory started at a lower point and ended at a higher one, in line with the system-level fairness criterion (SP) being met by the end of the disclosure, the two did not move in step. This is consistent with the view that perceived fairness can deviate from the fairness pursued at the system level and can evolve as more information is disclosed. Disclosure can thus change how people evaluate a decision without changing the outcomes or the system-level fairness condition. For researchers, a single rating reflects only the information participants have at that moment, so studies should report what participants were shown and, where possible, measure perceptions at several points. For practitioners who communicate decisions to applicants, it means considering what comparative information to provide and when, since this may shift perceived fairness independently of the system's actual behavior, and may matter particularly for applicants who are rejected.

In addition, participants reported anchoring their judgments primarily on job-relevant attributes, such as work experience and technical skills, and on the overall pattern of outcomes, while some compared themselves with specific, similar applicants. This suggests that applicants may judge fairness by whether outcomes appear consistent with qualifications and with those of comparable others. For researchers, referent and rationale data can inform which comparison groups and fairness notions are worth examining, for example metrics that compare similarly qualified applicants. For practitioners, explanations of hiring decisions may be more meaningful if they refer to job-relevant criteria and to how the applicant compares with others of similar qualifications. 

\subsection{Limitations}

This study has several limitations. First, the pilot study uses synthetic recruitment data and a simulated hiring scenario. Although this design provides experimental control over applicants' characteristics, outcomes, and the fairness properties of the candidate pool, participants' judgments may differ in real hiring contexts where decisions have greater personal and material consequences. Second, the present study focuses on SP. Although the tool can be configured to examine other fairness metrics and disclosure strategies, these configurations remain to be empirically tested. Third, the study observes comparison referents reported by participants rather than experimentally manipulating the availability of particular referents. The results therefore cannot establish whether specific comparison targets causally produce changes in perceived fairness. Future research could address these limitations by examining more ecologically valid hiring contexts, varying the underlying fairness conditions and disclosure trajectories, and experimentally manipulating the availability and relevance of comparison targets.

\bibliographystyle{ACM-Reference-Format}
\bibliography{ref}

\newpage
\section*{Ethical Considerations Statement}
Our pilot study involved 57 participants, all of whom were university students. Participants used the tool to take part in a simulated hiring scenario in which they played the role of a job applicant. The dataset, the hiring decisions, and the other applicants' profiles were synthetic, and no real applicant data were used. We did not collect any personal data: participants' responses consisted only of their fairness ratings and their answers to the questionnaire about the attributes they considered, and these responses could not be linked to any individual. Because no personal data were collected, the study was not subject to institutional review board (IRB) review. Participation was voluntary, and participants were told that the scenario was simulated and that they could stop at any time.

\section*{Generative AI Usage Statement.}
The authors used Claude (Anthropic, claude-sonnet-5-5) and ChatGPT (OpenAI, GPT-6.1 Sol) during manuscript preparation and tool development. These tools supported proofreading of manuscript text, formatting of tables and figures, and coding support for the implementation of the tool. All content was reviewed by the authors, who take full responsibility for the originality, accuracy, and integrity of the manuscript, including its references and citations.

\end{document}